\documentclass[11pt,a4paper]{article}
\usepackage[T1]{fontenc}
\usepackage{lmodern,amsmath,amssymb,amsthm,mathtools,microtype}
\usepackage[margin=24mm,headheight=14pt]{geometry}
\usepackage{booktabs,array,enumitem,xcolor}
\usepackage[colorlinks=true,linkcolor=blue!45!black,citecolor=blue!45!black,urlcolor=blue!45!black]{hyperref}
\hypersetup{pdftitle={Exact static two-body gravitational potential at second self-force order},pdfauthor={Ricardo Monteiro}}
\usepackage{caption}
\newcommand{\dd}{\mathrm d}
\newcommand{\atanh}{\operatorname{atanh}}
\newcommand{\FP}{\operatorname{FP}}
\newcommand{\DR}{\mathrm{DR}}
\newcommand{\Li}{\operatorname{Li}}
\newcommand{\ii}{\mathrm i}
\renewcommand{\Im}{\operatorname{Im}}
\allowdisplaybreaks[2]
\numberwithin{equation}{section}
\usepackage{eso-pic}
\newcommand{\preprint}[1]{%
  \AddToShipoutPictureFG*{%
    \AtPageUpperLeft{%
      \put(\LenToUnit{\dimexpr\paperwidth-1.5cm\relax},
           -\LenToUnit{1.5cm}){%
        \makebox(0,0)[r]{\small #1}%
      }%
    }%
  }%
}
\preprint{QMUL-PH-26-48}
\title{Exact static two-body gravitational potential \\ at second self-force order}
\author{Ricardo Monteiro\\[5pt]
\small Centre for Theoretical Physics, Department of Physics and Astronomy,\\
\small Queen Mary University of London, E1 4NS, United Kingdom}
\date{}
\begin{document}
\maketitle

\begin{abstract}
We derive the static two-body potential for non-spinning point masses in general relativity to all powers in Newton's constant $G$ at second self-force order, that is, to cubic order in the light mass. The derivation employs harmonic gauge and dimensional regularisation, such that it is directly comparable to analogous computations in post-Newtonian effective field theory. While at first self-force order the static potential can be described in terms of elementary functions, at second self-force order we find in addition dilogarithms and a generalised hypergeometric function ${}_5F_4$. One of the ingredients in the derivation is the Bach--Weyl solution to linear order in the light mass. Our exact-in-$G$ result reproduces previously known coefficients in the second self-force sector up to $G^{12}$.
\end{abstract}

\section{Introduction and result}\label{sec:intro}

The static two-body potential is the part of the conservative effective action of two point masses that survives when their velocities are set to zero. In the effective-field-theory approach to the post-Newtonian problem~\cite{GoldbergerRothstein,Porto,LeviReview}, it is computed in harmonic gauge with dimensional regularisation. While it is gauge dependent and therefore not an observable by itself, it is arguably the simplest part of the two-body problem. It is, therefore, natural to target this part when attempting all-order resummations in Newton's constant $G$. For general masses, the static potential had been known through $G^8$~\cite{Foffa4PN,DamourJaranowski,Foffa5PN,Blumlein5PN,Brunello6PN,Brunello} until recent advances took this to $G^{12}$~\cite{LiuYuan}. For small mass ratio, the progress has been even more impressive, and the static potential is now known to all orders in $G$ up to quadratic order in the light mass, that is, to first self-force order~\cite{LiuYuan,Monteiro1SF}. In this paper, we determine the static potential to cubic order in the light mass, that is, to second self-force order.

One motivation for us to pursue this problem was a hypothetical relation between the static potential and the Bach--Weyl solution~\cite{Weyl,BachWeyl,IsraelKhan}. The latter is an exact metric representing two black holes held in a static configuration by a strut, a negative-tension conical singularity. For previous discussions of this solution related to our goal, see~\cite{CostaPerry,LaHayePoisson}. Significant hurdles obscure a possible relation: the Bach--Weyl metric is a strictly four-dimensional solution whereas the two-body potential has been computed in dimensional regularisation; and moreover it is sourced not just by the two black-hole masses but also by the strut, which is absent in the standard two-body problem. Nevertheless, it is rewarding to have found some role for the Bach--Weyl solution in the result reported here, as we shall describe.

For masses $M$ and $m$ at harmonic-coordinate separation $R$, we write, as in ref.~\cite{Monteiro1SF},
\begin{equation}\label{eq:Vsf}
 V_{\rm static}=M\left[\frac mM\,v_{0SF}(u)+\frac{m^2}{M^2}\,v_{1SF}(u)+\frac{m^3}{M^3}\,v_{2SF}(u)+O\!\left(\frac{m^4}{M^4}\right)\right],\qquad u=\frac{GM}R,
\end{equation}
where $v_{nSF}$ is the contribution at $n$-th self-force order~\cite{PoundWardell}; we use $c=1$. The zeroth and first self-force orders are, respectively,
\begin{equation}\label{eq:v1SF}
v_{0SF}=\sqrt{\frac{1-u}{1+u}}-1, \qquad v_{1SF}(u)=\frac{u^2\left[1-4u+\frac43u^2\atanh u\right]}{2(1-u)(1+u)^3}.
\end{equation}
The first follows straightforwardly from a probe on the Schwarzschild background in harmonic coordinates, whereas the second requires a much more elaborate two-point function on the Schwarzschild metric, with dimensional regularisation and boundary conditions to match the effective field theory of point masses~\cite{LiuYuan,Monteiro1SF}. Here, we obtain $v_{2SF}$ exactly in $u$.

Regarding second self-force order, let us mention that calculations have been carried out for quasicircular binaries~\cite{Pound2SF,Wardell2SF,Upton2SF}, and effects have recently been computed in conservative scattering at fifth post-Minkowskian order~\cite{Bern2SF,Driesse2SF}. Self-force formalisms that aim to keep $G$ to all orders have also been developed in~\cite{CheungEFT,CheungEFTlong,KosmopoulosSolon,Bohnenblust}. The perturbative construction of the Schwarzschild metric~\cite{DamgaardLee,MougiakakosVanhove} and the resummation of gravitational Compton scattering off it~\cite{BrunelloCompton} are also related.

We now report our closed-form exact-in-$u$ result:
\begin{equation}\label{eq:mainresult}
 v_{2SF}(u)=V_{\rm dilog}(u)-\frac{32\,u^7}{9(1-u)^{5/2}(1+u)^{11/2}}\;{}_5F_4\!\left(\begin{matrix}1,1,1,1,3\\ \tfrac12,\tfrac32,\tfrac52,2\end{matrix};-\frac{u^2}{1-u^2}\right),
\end{equation}
where $V_{\rm dilog}$ is a combination of elementary functions and dilogarithms, which we present in Appendix~\ref{app:formulas}, eqs.~\eqref{eq:Vdilog}--\eqref{eq:Rres}. These expressions are valid for $0<u<1$.\footnote{For $u>1/\sqrt2$, the defining power series of ${}_5F_4$
no longer converges. We use its analytic continuation along
the negative real axis, where the function remains real and
regular.} Expanding for small $u$, we find
\begin{align}\label{eq:v2full}
 v_{2SF}(u)={}&-\frac{u^3}2+6u^4-\frac{141}4u^5+\frac{653}6u^6-\frac{37651}{144}u^7+\frac{1059}2u^8-\frac{1387541}{1440}u^9\notag\\
 &+\frac{129269}{80}u^{10}-\frac{9263679437}{3628800}u^{11}+\frac{129106847}{33600}u^{12}\notag\\[4pt]
 &-\frac{40402390397}{7257600}u^{13}+\frac{28340692507}{3628800}u^{14}-\frac{2504168177676101}{234710784000}u^{15}\notag\\
 &+\frac{34825330150693}{2444904000}u^{16}-\frac{2253164513309681417}{120829111603200}u^{17}\notag\\
 &+\frac{2416036977152751803}{100690926336000}u^{18}+O(u^{19}).
\end{align}
The coefficients through $u^{12}$ agree with ref.~\cite{LiuYuan}, while the coefficients of all higher powers are novel.

The outline of the paper matches the steps in the derivation. Just like $v_{1SF}$ was generated by a two-point function in an auxiliary theory with a linearly-coupled source, $v_{2SF}$ is generated here by a three-point function. The basic set-up, which we describe in Section~\ref{sec:setup}, follows refs.~\cite{Brunello,Monteiro1SF}, with an added parameter $\lambda$ on the gauge-fixing part of the effective-field-theory action as in ref.~\cite{LiuYuan}, with physical value $\lambda=1$. The non-trivial piece that determined $v_{1SF}$ in \cite{Monteiro1SF} was $C(u)$, here called $C_2(u)$ given it is a two-point function; and for $v_{2SF}$ the non-trivial piece is $C_3(u)$. In Section~\ref{sec:ward}, we use the diffeomorphism Ward identity, which is non-trivial due to the fixed positions of the masses, to decompose $C_3$ into separate contributions with two unknown parts. The first of these is $C_3|_{\lambda=0}$, which is the value of $C_3$ in what we call the ``constrained theory'', and this is obtained in Section~\ref{sec:reference}; it is here that we make use of the Bach--Weyl solution. The second unknown part, obtained in Section~\ref{sec:pairings}, is what we call the ``pairings''; these provide the translation from the constrained theory at $\lambda=0$ to the physical case $\lambda=1$. In between these sections, Section~\ref{sec:dimreg} focuses on dimensional regularisation, showing explicitly why taking three spatial dimensions too early in the calculation would miss finite contributions. Appendix~\ref{app:formulas} presents $V_{\rm dilog}(u)$ from~\eqref{eq:mainresult}. Appendix~\ref{app:moments} shows how the dilogarithms and the ${}_5F_4$ function in~\eqref{eq:mainresult} are obtained by summing a series of Legendre functions. Ancillary files provided with this paper contain intermediate formulas that we do not print, code that helps reproduce the derivation, and code that evaluates our result explicitly, leading e.g.~to \eqref{eq:v2full}.

\paragraph{Note added.} While this paper was being completed, ref.~\cite{LiuZhang} appeared, which obtains the same potential, also as a function of the gauge parameter $\lambda$, and outlines a derivation whose details are deferred to a companion paper. The results are equivalent even though the explicit form is distinct: ref.~\cite{LiuZhang} expresses the Legendre sum through a ${}_4F_3$ function and products of complete elliptic integrals, whereas our result~\eqref{eq:mainresult} uses a ${}_5F_4$ function.

\section{Auxiliary sources and the static 2SF potential}\label{sec:setup}

We review in this section how the problem was set up in refs.~\cite{Brunello,Monteiro1SF}, and apply this explicitly to the second self-force order. The static metric with $d$ spatial dimensions can be written as~\cite{KolSmolkin,KolSmolkinGauge}
\begin{equation}
\dd s^2=e^{2\phi}\dd t^2-e^{-2\phi/(d-2)}\gamma_{ij}\dd x^i\dd x^j,
\end{equation}
with a scalar $\phi$ and a reduced spatial metric $\gamma_{ij}$. The two bodies, of masses $m_1=M$ and $m_2=m$, are held at $\mathbf x_1$ and $\mathbf x_2$, with $R=|\mathbf x_2-\mathbf x_1|$. While the worldline couplings are $-m_ae^{\phi(\mathbf x_a)}$, we replace them by simpler linear couplings to auxiliary sources $J_a$. We define
\begin{equation}\label{eq:W}
 W(J_1,J_2;R)=\operatorname{stat}_{\phi,\gamma_{ij}}\Bigl[\mathcal S_{\rm bulk}+J_1\phi(\mathbf x_1)+J_2\phi(\mathbf x_2)\Bigr],
\end{equation}
where $\operatorname{stat}_{\phi,\gamma_{ij}}$ denotes evaluation on the equations of motion for $\phi$ and $\gamma_{ij}$, and $\mathcal S_{\rm bulk}$ denotes the static Einstein--Hilbert action per unit time with harmonic gauge fixing; to be seen in eq.~\eqref{eq:Slambda} with $\lambda=1$. From this problem with auxiliary sources, we construct the potential $V_{\rm static}$ by eliminating the sources~\cite{Brunello,Monteiro1SF}. First, we jointly solve $\Phi_a=\partial W/\partial J_a$ and $J_a=-m_ae^{\Phi_a}$ to find $\Phi_a(M,m;R)$. Second, it can be shown that $\partial V_{\rm static}/\partial m=e^{\Phi_2}-1$ at fixed $M$ and $R$. Finally, this formula can be integrated from $m=0$ to give $V_{\rm static}$.

The self-force expansion means that we expand in the light source at fixed heavy source. We will aim to work with dimensionless quantities where possible. We define the dimensionless source strengths $a=-GJ_1/R$ and $b=-GJ_2/R$, as well as the dimensionless functional $\widehat W=(G/R)W$. The self-force expansion is
\begin{equation}\label{eq:What}
 \widehat W(a,b)=b\atanh a+\frac12\,b^2\,C_2(a)+b^3C_3(a)+O(b^4),\qquad
 C_2(a)=\frac{4a^2}{(1-a^2)^2}\left(1-\frac a3\atanh a\right).
\end{equation}
The first term corresponds to the heavy field $-\atanh(aR/r)$ at $r=R$, determined by the Schwarzschild geometry in harmonic coordinates. In the second term, $C_2$ is the first-self-force response of ref.~\cite{Monteiro1SF} with $u$ replaced by $a$. The variables $a$ and $b$ measure the auxiliary sources, not the masses: on the stationary solution $a=u\,e^{\Phi_1}$ with $\Phi_1=O(m)$, so $a$ equals $u=GM/R$ only at leading order, and the conversion~\eqref{eq:v2fromF3} below accounts for the difference. The cubic coefficient $C_3$ is the target of our paper. Its Taylor coefficients are the connected tree-level correlators $\overline\Gamma_{3,n}$ with three light and $n$ heavy insertions, in the normalisation of refs.~\cite{Brunello,Monteiro1SF},
\begin{equation}\label{eq:F3Gamma}
 C_3(a)=\sum_{n\ {\rm odd}}\frac{\overline\Gamma_{3,n}}{3!\,n!}\,a^n .
\end{equation}
Because $W$ is symmetric under $J_a\to-J_a$, $\widehat W$ is symmetric under $(a,b)\to(-a,-b)$. Hence $C_3$ is an odd function of $a$ as indicated above.

Let us now relate $C_3$ to the dimensionless potential $v_{2SF}$ in~\eqref{eq:Vsf}. It is convenient also to define the dimensionless quantity $\hat m=Gm/R$. We need to solve $a=u\,e^{-\partial_a\widehat W}$ and $b=\hat m\,e^{-\partial_b\widehat W}$ order by order in $\hat m$, and then integrate $\partial_{\hat m}(GV_{\rm static}/R)=e^{-\partial_b\widehat W}-1$. This gives
\begin{equation}\label{eq:v2fromF3}
 v_{2SF}(u)=u^2e^{3w_1}\left[\frac12\Bigl(C_2-\frac u{(1-u^2)^2}\Bigr)^2-\frac{u^3}{(1-u^2)^4}+\frac{uC_2'}{2(1-u^2)}-\frac u{6(1-u^2)^3}-C_3(u)\right],
\end{equation}
with $w_1=-\atanh u$, and where now $C_2$ and $C_3$ are functions of $u$.

The challenge is, therefore, to determine the solutions for $\phi$ and $\gamma_{ij}$ with which to evaluate $W$ in \eqref{eq:W}. In our setting with fixed heavy source, these fields can be split as $X=\bar X+\delta X$, where $\bar X$ correspond to the dimensionally-continued Schwarzschild metric of the heavy source $J_1$, and $\delta X$ are the response to the light source $J_2$. At second self-force order, due to stationarity, we need only the linear response $\delta X_{\text{lin}}$ to the light source at fixed heavy source, such that $\delta X=J_2\, \delta X_{\text{lin}}+O(J_2^2)$. More concretely, we have
\begin{equation}
 C_3(a)=-\left(\frac RG\right)^2\frac1{3!}\,
 \mathcal S_{\rm bulk}^{(3)}[\bar X]
 \bigl(\delta X_{\text{lin}},\delta X_{\text{lin}},
       \delta X_{\text{lin}}\bigr).
\end{equation}
The superscript in $ \mathcal S_{\rm bulk}^{(3)}$ denotes the third functional variation of the bulk action, evaluated at the heavy-source background $\bar X$ and contracted with three copies of $\delta X_{\text{lin}}$.

The fields $\delta X_\text{lin}$ contain all-order information in the heavy source. The prescription for their construction is that of the effective-field-theory problem with point masses at fixed positions. This means the expansion in the heavy source must reproduce the Born series around the flat Laplacian in $d$ dimensions. The translation to momentum space is that the propagator on the curved background of the heavy source is represented by a Born series with insertions of the heavy background around the flat-space propagator. This excludes additional homogeneous solutions to the linear response problem.

\paragraph{Conventions and dimensional regularisation.} 
We write $p=d-2=1+\epsilon$, put the heavy source at the origin, and use $r=|\mathbf x|$ and $\zeta=\frac{\mathbf x}{r}\cdot\frac{\mathbf x_2}{R}$. The sources have fixed positions and charges and no point multipoles. Dimensional regularisation is crucial, because it can leave finite contributions that are missed by setting $d=3$ too early. Consider the radial integral, for constant $\alpha\neq0$,
\begin{equation}\label{eq:critical}
 \int_0^\eta\dd r\,(d-3)\,r^{-1+\alpha(d-3)}=\frac{\eta^{\alpha(d-3)}}\alpha\;\longrightarrow\;\frac1\alpha\qquad(d\to3).
\end{equation}
Its integrand vanishes at $d=3$, but the integral gives a finite constant, which would be missed by naively setting $d=3$ on the left-hand side. Such terms arise near the sources, and we treat them by what we call the endpoint rule. At each order in $a$, a field is a finite sum of radial families $a^kr^{b_0+b_1p}f(\zeta;p)$ with integers $b_0,b_1$. The integrals appearing later denoted as $\int_\DR$ are taken family by family at generic $d$, with $d\to3$ afterwards; setting $d=3$ first is what we call the strict evaluation. Near a source, a product of fields that goes as $r^{-1}$ at $d=3$, which we call critical, has an angularly averaged density $\kappa_\alpha(\epsilon)\,r^{-1+\alpha\epsilon}$, with a nonzero integer $\alpha$ that depends on the families. Considering~\eqref{eq:critical}, three cases arise. If $\kappa_\alpha(0)\neq0$, the integral has a pole in $\epsilon$. If $\kappa_\alpha=O(\epsilon)$, as in the example~\eqref{eq:critical}, there is no pole, but the region near the source contributes the finite endpoint term $\kappa_\alpha'(0)/\alpha$, times the solid angle and the normalisation of the integral; the strict evaluation misses this contribution. If $\kappa_\alpha=O(\epsilon^2)$, it contributes nothing. Similarly, it is important to perform integrations by parts at generic \(d\), before taking the limit \(d\to3\).

\section{The Ward identity and the assembly formula}\label{sec:ward}

The only quantity still needed in~\eqref{eq:v2fromF3} is $C_3(a)$. In this section, we first impose the harmonic condition as a constraint and then use a Ward identity to recover the gauge-fixed theory. The resulting formula~\eqref{eq:F3assembly} requires three inputs: the `constrained value' $C_3(a;0)$, calculated in Section~\ref{sec:reference}, and the two pairings $\mathcal J_0$ and $K$, analysed in Section~\ref{sec:dimreg} and evaluated in Section~\ref{sec:pairings}.

\paragraph{The Ward identity.} Write $A^{ij}=\sqrt\gamma\,\gamma^{ij}$ for the densitised inverse metric. The harmonic-gauge-fixing term of ref.~\cite{Monteiro1SF} equals $\frac12(A^{-1})_{ij}\,\partial_kA^{ik}\,\partial_lA^{jl}$, and we weight it by $1/\lambda$ as in ref.~\cite{LiuYuan}:
\begin{equation}\label{eq:Slambda}
\begin{gathered}
 \mathcal S_\lambda=\mathcal S_{\rm EH}-\frac1{32\pi G_d\lambda}\int\dd^dx\,(A^{-1})_{ij}\,\partial_kA^{ik}\,\partial_lA^{jl},\\
 \mathcal S_{\rm EH}=-\frac1{16\pi G_d}\int\dd^dx\sqrt\gamma\left[\frac{d-1}{d-2}\,\gamma^{ij}\partial_i\phi\partial_j\phi-R[\gamma]\right],
\end{gathered}
\end{equation}
such that $\mathcal S_\mathrm{bulk}$ in \eqref{eq:W} is $\mathcal S_\lambda|_{\lambda=1}$.
To make the action linear in $\lambda$ and regular at $\lambda=0$, we replace the gauge-fixing term by $\frac1{16\pi G_d}\int\dd^dx\,(-Z_i\partial_jA^{ij}+\frac\lambda2A^{ij}Z_iZ_j)$, with an auxiliary covector $Z_i$. Its field equation is algebraic, $\partial_jA^{ij}=\lambda A^{ij}Z_j$, and for $\lambda\neq0$ eliminating $Z_i$ gives back~\eqref{eq:Slambda}. At $\lambda=0$, $Z_i$ becomes a Lagrange multiplier imposing the harmonic condition $\partial_jA^{ij}=0$; we call this the constrained theory. More generally, we write $W_\lambda$ and $C_3(a;\lambda)$ for the quantities built with $\mathcal S_\lambda$. The multiplier need not vanish at $\lambda=0$: it enters the field equation of $A^{ij}$ through $\partial_{(i}Z_{j)}+\frac\lambda2Z_iZ_j$, so the harmonic condition holds exactly while $Z_i$ still affects the metric. The Ward identity below fixes $Z_i$ in terms of the forces on the two bodies, and in Section~\ref{sec:reference} we relate it to the Bach--Weyl strut.

Working towards $W_\lambda$, we now consider $\mathcal S_\lambda+J_1\phi(\mathbf x_1)+J_2\phi(\mathbf x_2)$.  Under a spatial diffeomorphism generated by a compactly supported \(\xi^i\), we vary the fields but must hold the source positions fixed. The only bulk term in $\mathcal S_\lambda$ whose variation need not integrate to zero is \(-Z_i\partial_jA^{ij}\), or equivalently \(A^{ij}\partial_iZ_j\) up to a total derivative. For any covector \(Z\), the Lie derivatives of \(A\) and \(Z\) give
\begin{equation}\label{eq:covector}
 \delta_\xi(A^{ij}\partial_iZ_j)=\partial_k(\xi^k A^{ij}\partial_i Z_j)
                  + A^{ij} Z_k\,\partial_i\partial_j\xi^k .
\end{equation}
Integrating the last term twice by parts and adding the variation of the fixed sources gives the Ward identity
\begin{equation}\label{eq:ward}
 \partial_i\partial_j\bigl(A^{ij}Z_k\bigr)=-16\pi G_d\sum_{a=1,2}J_a\,\partial_k\phi_{\rm reg}(\mathbf x_a)\,\delta_a(\mathbf x), \qquad \delta_a(\mathbf x)=\delta^{(d)}(\mathbf x-\mathbf x_a).
\end{equation}
The right-hand side represents the forces, equal and opposite, that keep the sources static: we have $J_2\partial_k\phi_{\rm reg}(\mathbf x_2)=-J_1\partial_k\phi_{\rm reg}(\mathbf x_1)=e_k\partial_RW_\lambda$, where $\mathbf e=(\mathbf x_2-\mathbf x_1)/R$ is the unit vector towards the light body. The Ward identity \eqref{eq:ward} therefore determines $Z_i$ in terms of a scalar kernel \(g_\lambda\),
\begin{equation}\label{eq:g}
Z_k=4G_d\,(\partial_RW_\lambda)\,e_k\,g_\lambda,
\qquad
-\partial_i\partial_j(A^{ij}g_\lambda)
=4\pi(\delta_2-\delta_1),
\end{equation}
where the solution is fixed by the point-source prescription of Section~\ref{sec:setup}. By stationarity, only the explicit dependence of the action on \(\lambda\) contributes to \(\partial_\lambda W_\lambda\), so that
\begin{equation}
\begin{aligned}
\partial_\lambda W_\lambda
=\frac1{32\pi G_d}\int_\DR\dd^dx\,A^{ij}Z_iZ_j=\frac{G_d}{2\pi}(\partial_RW_\lambda)^2
\int_\DR\dd^dx\,A^{ij}e_ie_j\,g_\lambda^2.
\end{aligned}
\label{eq:dW}
\end{equation}
The kernel $g_\lambda$ depends on the full two-body metric. We use it order by order in the light source. Recall that we seek the piece of $W_\lambda$ that is cubic in the light source $b$. Because $\partial_R W_\lambda=O(b)$, we need the kernel at $O(b)$ only. Previously, ref.~\cite{LiuYuan} obtained the kernel at order $O(b^0)$, that is, only on the heavy background.

\paragraph{Expansion in the light source.}
As just explained, we seek the response of the kernel at linear order in the light source $b$, exactly in the fixed heavy source $a$. We set $\mathbf x_1$ at the origin and $\mathbf x_2=\mathbf e_z$, so that $R=1$ and $\zeta=\frac{\mathbf x}{r}\cdot\frac{\mathbf x_2}{R}=z/r$. Expanding,
\begin{equation}\label{eq:respAg}
 A^{ij}=\bar A^{ij}+b\,h_\lambda^{ij}+O(b^2),
 \qquad g_\lambda=g+b\,g_\lambda^{(1)}+O(b^2).
\end{equation}
Note that, in the absence of the light source, the force vanishes and hence \(Z_i=0\) by the Ward identity. The heavy background is therefore harmonic and independent of \(\lambda\). Using that harmonic condition $\partial_j\bar A^{ij}=0$, we obtain from \eqref{eq:g}
\begin{equation}
 D_0g=4\pi(\delta_2-\delta_1),\qquad
 D_0g_\lambda^{(1)}=\partial_i\partial_j(h_\lambda^{ij}g),
 \qquad \mathrm{where} \quad D_0=-\partial_i(\bar A^{ij}\partial_j)
 =-\bar A^{ij}\partial_i\partial_j.
\end{equation}
At $d=3$, we have $\bar A^{ij}=\delta^{ij}-a^2x^ix^j/r^4$, and the first
equation above has the elementary solution
\begin{equation}\label{eq:greens}
 g=G_L-G_H,\qquad G_L=\frac1\varrho,\qquad
 G_H=\frac{\atanh(a/r)}a,\qquad
 \varrho^2=r^2+1-2r\zeta-a^2(1-\zeta^2),
\end{equation}
where $D_0G_L=4\pi \delta_2$ and $D_0G_H=4\pi \delta_1$. The light body sits at $r=z=1$, so at $ \varrho=0$.

We can avoid solving for $g_\lambda^{(1)}$ by introducing the
adjoint $v$, defined on the heavy background by $D_0v=\bar A^{zz}g$. By
self-adjointness of $D_0$ and integration by parts,
\begin{equation}
\begin{aligned}
 \int_\DR\dd^dx\, \bar A^{zz}g^2
 &=\int_\DR\dd^dx\, (D_0v)g=\int_\DR\dd^dx\, vD_0g=4\pi(v_2-v_1),\\
 \int_\DR\dd^dx\, \bar A^{zz}g\,g_\lambda^{(1)}
 &=\int_\DR\dd^dx\, (D_0v)g_\lambda^{(1)}=\int_\DR\dd^dx\, vD_0g_\lambda^{(1)}
 =\int_\DR\dd^dx\, h_\lambda^{ij}g\,\partial_i\partial_jv,
\end{aligned}
\end{equation}
where in the first line we use the dimensionally regulated values \(v_a=v_{\rm reg}(\mathbf x_a)\). The integral in \eqref{eq:dW} becomes
\begin{equation}
 \frac1{2\pi}\int_\DR\dd^dx\,A^{zz}g_\lambda^2
 =2(v_2-v_1)+b\,\mathcal J[h_\lambda]+O(b^2),
\end{equation}
where
\begin{equation}\label{eq:Jdef}
 \mathcal J[h]=\frac1{2\pi}\int_\DR\dd^dx\,h^{ij}T_{ij},
 \qquad T_{ij}=e_ie_jg^2+2g\,\partial_i\partial_jv.
\end{equation}

Now we turn to the prefactor of \eqref{eq:dW}, associated to the force. At leading order in $b$,
$-G\,\partial_RW_\lambda=ab/(1-a^2)+O(b^2)$. Since the coefficient of $b^2$ in $\widehat W_\lambda$ vanishes at $\lambda=0$~\cite{LiuYuan}, integrating~\eqref{eq:dW}
at this order gives
\begin{equation}
 [b^2]\widehat W_\lambda
 =2\lambda f^2(v_2-v_1)=\frac{\lambda}{2}\,C_2(a), \qquad f=\frac{a}{1-a^2}.
\end{equation}
Differentiating at fixed sources $J_1$ and $J_2$ before setting $R=1$, we obtain
\begin{equation}
 -G\,\partial_RW_\lambda
 =(a\partial_a+b\partial_b-1)\widehat W_\lambda
 =bf+\frac{\lambda b^2}{2}(C_2+aC_2')+O(b^3).
\end{equation}
Combining the expansions of the force and the integral involving the kernel,
the $b^3$ piece of~\eqref{eq:dW} leads to
\begin{equation}
 \partial_\lambda C_3(a;\lambda)
 =f^2\mathcal J[h_\lambda]
 +\frac{\lambda C_2}{2f}(C_2+aC_2').
\end{equation}
As shown in Section~\ref{sec:reference}, the response is affine
in $\lambda$, that is, $h_\lambda=h_0+\lambda h_g$, where $h_g$ is a pure gauge mode. Writing
$\mathcal J_0=\mathcal J[h_0]$ and $\mathcal J_g=\mathcal J[h_g]$,
we integrate from $\lambda=0$ to $\lambda=1$ to obtain
\begin{equation}\label{eq:C3first}
 C_3=C_3(a;0)+\frac{C_2}{4f}(C_2+aC_2')
 +f^2\left(\mathcal J_0+\frac12\mathcal J_g\right).
\end{equation}

\paragraph{The adjoint and the gauge pairing.} The adjoint is elementary,
\begin{equation}\label{eq:adjoint}
 v=-\frac\varrho2+\frac{r(1+\zeta^2)}4+\left[\frac{(r^2-a^2)(1-\zeta^2)}{4a}-\frac a6\right]\atanh\frac ar.
\end{equation}
Its homogeneous part is fixed by the Born prescription. It splits according to the two terms of $g$ in \eqref{eq:greens}: the light part $v_L=-\varrho/2$ solves $D_0v_L=\bar A^{zz}G_L$, and the heavy part $v_H=v+\varrho/2$ solves $D_0v_H=-\bar A^{zz}G_H$. At the light body, $\varrho$ vanishes and its gradient is odd in direction, so the light part contributes neither to the regular value $v_2$ nor to $(\partial_zv)_2$. Both come from $v_H$, which obeys the scaling property $v_H(\sigma\mathbf x;\sigma a)=\sigma\,v_H(\mathbf x;a)$. Hence, on the positive $z$ axis $v_H$ equals $z\,v_2(a/z)$, and we have
\begin{equation}\label{eq:sourcevalues}
 v_2=\frac12-\frac a6\atanh a,\qquad
 (\partial_zv)_2=v_2-av_2'=\frac12+\frac{a^2}{6(1-a^2)}.
\end{equation}
At the heavy body, the value of $v_H$ is $\frac1{4\pi}\int_\DR\dd^dx\,(D_0G_H)\,v_H=-\frac1{4\pi}\int_\DR\dd^dx\,G_H\bar A^{zz}G_H$; this is a heavy self-term, which is scaleless order by order in $a$ and so vanishes in dimensional regularisation. The value of the light part $v_L$ at the heavy body is $\frac1{4\pi}\int_\DR\dd^dx\,G_H\bar A^{zz}G_L$, which in the same way is $-v_H$ at the light body. Thus $v_1=-v_2$, without evaluating~\eqref{eq:adjoint} at $r=0$, and $v_2-v_1=1-\frac a3\atanh a$, so that the $b^2$ order of~\eqref{eq:dW} reproduces $C_2$ of \eqref{eq:What}.

We now turn to $\mathcal J_g=\mathcal J[h_g]$, using \eqref{eq:Jdef}.
First, we apply the covector identity~\eqref{eq:covector} to the test covector $Z_i=\partial_i v$. Set $A=\bar A$ and $s=\xi^i\partial_i v$. For $h=\mathcal L_\xi\bar A$, one has $\partial_j h^{ij}=D_0\xi^i$. Using $\delta_\xi Z_i=\partial_i s$ in the variation gives
\begin{equation}
 h^{ij}\partial_i\partial_j v=D_0s-\partial_i(\xi^iD_0v)-\partial_i v\,D_0\xi^i .
\end{equation}
We combine this with $h^{zz}=\partial_i(\xi^i\bar A^{zz})-2\bar A^{iz}\partial_i\xi^z$ and $D_0v=\bar A^{zz}g$, and move $D_0$ from $s$ to $g$. The resulting identity gives the integrand in \eqref{eq:Jdef}:
\begin{equation}\label{eq:pairings}
\begin{gathered}
 h^{ij}T_{ij}=\partial_i\mathcal F^i+2s\,D_0g-2g\,\partial_iv\,D_0\xi^i-2g^2\bar A^{iz}\partial_i\xi^z,\\
 \mathrm{with} \quad \mathcal F^i=2\bar A^{ij}(s\partial_jg-g\partial_js)-\xi^i\bar A^{zz}g^2 .
\end{gathered}
\end{equation}
At $d=3$,~\eqref{eq:g} gives $Z_i=-4bf\,e_ig+O(b^2)$, since $G\partial_RW_\lambda=-bf+O(b^2)$. For $h_g$, the generator obeys $\xi^z=-4f(v-v_1)$ and $D_0\xi^i=-4f\bar A^{iz}g$, as we will find in Section~\ref{sec:reference}. In the integral of~\eqref{eq:pairings} the divergence drops out, and the last two terms each give $8fK$, where
\begin{equation}\label{eq:K}
 K=\int_\DR\dd^dx\,g^2\,\bar A^{iz}\partial_iv .
\end{equation}
The term $2sD_0g$ gives the contact terms $8\pi(s_2-s_1)$, since $D_0g=4\pi(\delta_2-\delta_1)$, where $s_a$ are the values of $s=\xi^i\partial_iv$ at the sources. In dimensional regularisation, a function multiplying a delta function is replaced by its value at the support, and the value of a product is the product of the values, before taking $d\to3$~\cite[eqs.~(3.8)--(3.10)]{BDE}. By axial symmetry, the displacement at either source is purely longitudinal, so $s_a=\xi^z_a(\partial_zv)_a$. Since $\xi^z=-4f(v-v_1)$ vanishes at the heavy source, only the light source contributes, with $s_2=-4f(v_2-v_1)(\partial_zv)_2$. Using~\eqref{eq:sourcevalues} and $v_2-v_1=C_2/(4f^2)$, we find
\begin{equation}
 \mathcal J_g=\frac{8f}\pi\,K-16f(v_2-v_1)(\partial_zv)_2
 =\frac{8f}\pi\,K-\frac{2(3-2a^2)}{3a}\,C_2 .
\end{equation}
Section~\ref{sec:dimreg} explains why the analytic prefactors can be evaluated at $d=3$.

Inserting $\mathcal J_g$ into \eqref{eq:C3first} gives
\begin{equation}\label{eq:F3assembly}
 C_3(a)=C_3(a;0)+\frac{C_2\,(C_2+aC_2')}{4f}+f^2\left[\mathcal J_0(a)+\frac{4f}\pi\,K(a)-\frac{3-2a^2}{3a}\,C_2\right],
\end{equation}
where we recall that $f=a/(1-a^2)$. 
The three terms come from the constrained action, the change of the force and the change of the kernel. At order $a^3$ they give $14=2/3+12+4/3$, and without the contact term the last would be $16/3$.
We will determine the constrained value $C_3(a;0)$ in Section~\ref{sec:reference}, and the pairings $\mathcal J_0(a)$ and $K(a)$ in Section~\ref{sec:pairings}.

\section{The constrained value}\label{sec:reference}

In this section, we show that
\begin{equation}\label{eq:F3ref}
 C_3(a;0)=\frac a{3(1-a^2)^2}=\sum_{n\geq0}\frac{n+1}3\,a^{2n+1}.
\end{equation}
At $\lambda=0$, the cubic action reduces at $d=3$ to fluxes at the two sources; dimensional continuation cancels the heavy flux order by order in $a$, and the light flux gives~\eqref{eq:F3ref}. The first step is a convenient representative of the constrained first response.

\paragraph{The Bach--Weyl solution and the removal of the strut.}
The Bach--Weyl solution~\cite{BachWeyl,IsraelKhan} describes two black holes held in static equilibrium by a conical singularity, the strut, on the axis between them. Like it, we work at $d=3$: the dimensional continuation is needed only near the sources.

The reduced metric in Weyl coordinates and the map from the harmonic coordinates of the heavy background are
\[
 \gamma=e^{2\mathcal K}(\dd\rho_W^2+\dd z^2)+\rho_W^2\dd\varphi^2,
 \qquad \rho_W^2=(r^2-a^2)(1-\zeta^2),\qquad z=r\zeta .
\]
Since $A^{\rho_W\rho_W}=A^{zz}=\rho_W$ and $A^{\rho_W z}=0$, the scalar equation away from the sources is the flat axisymmetric Laplace equation, whatever $\mathcal K$. In vacuum, $R_{ij}[\gamma]=2\partial_i\phi\,\partial_j\phi$. Using $R_{\rho_W\rho_W}-R_{zz}=2\partial_{\rho_W}\mathcal K/\rho_W$ and $R_{\rho_W z}=\partial_z\mathcal K/\rho_W$ gives
\begin{equation}\label{eq:BW}
 \partial_{\rho_W}\mathcal K
 =\rho_W\bigl[(\partial_{\rho_W}\phi)^2-(\partial_z\phi)^2\bigr],
 \qquad
 \partial_z\mathcal K=2\rho_W\,\partial_{\rho_W}\phi\,\partial_z\phi .
\end{equation}

In the Bach--Weyl solution, $\phi$ is the sum of the Newtonian potentials of two uniform rods. The heavy rod, the image of the sphere $r=a$, extends from $z=-a$ to $z=a$ and gives $\bar\phi=-aG_H$~\cite{Weyl}, with $\bar{\mathcal K}=0$ on the axis outside it. To first order in $b=-GJ_2/R$, the light rod acts as a point at $z=1$, giving $-bG_L=-b/\varrho$ since $\varrho^2=\rho_W^2+(z-1)^2$. Inserting $\phi=\bar\phi-bG_L+O(b^2)$ in~\eqref{eq:BW} gives $\mathcal K=\bar{\mathcal K}+b\,k_{\rm BW}+O(b^2)$, with
\begin{equation}
 k_{\rm BW}=2f\left(\frac{r-\zeta}{\varrho}-1\right).
\end{equation}
On the axis outside the rods the limiting ratio of circumference to proper radius is $2\pi e^{-\mathcal K}$, so regularity requires $\mathcal K=0$. The perturbation $k_{\rm BW}$ vanishes on the two outer segments but equals $-4f$ between the bodies, $a<z<1$: this is the strut.

In the auxiliary theory the forces holding the bodies apart enter through the multiplier. By~\eqref{eq:g}, $Z_i^{(1)}\dd x^i=-4f\,g\,\dd z$. The additional term on the right-hand side of the metric equation is $-b\,\partial_{(i}Z^{(1)}_{j)}$ at this order. This expression carries over to Weyl coordinates because $Z^{(1)}$ is proportional to $\dd z$ and $z$ is unchanged. Since neither $Z_i$ nor $\mathcal K$ enters the scalar equation, we can keep $\phi$ unchanged and seek a further shift $b\,k_Z$ in $\mathcal K$. The combinations $R_{\rho_W\rho_W}-R_{zz}$ and $R_{\rho_Wz}$ now give
\[
 \frac{2}{\rho_W}(\partial_{\rho_W}k_Z,\partial_z k_Z)
 =(\partial_z Z_z^{(1)},-\partial_{\rho_W}Z_z^{(1)})
 =-4f\,(\partial_zg,-\partial_{\rho_W}g).
\]
These equations are compatible since $g$ is harmonic. They also imply the remaining meridional equation $2(\partial_{\rho_W}^2+\partial_z^2)k_Z=\partial_z Z_z^{(1)}$, and the $\varphi\varphi$ component vanishes identically. Integrating the point and rod contributions to $g=G_L-G_H$ with $k_Z$ vanishing at infinity gives
\begin{equation}\label{eq:kZ}
 k_Z=-2f\left(\frac{z-1}{\varrho}-\zeta\right),\qquad
 k_W=k_{\rm BW}+k_Z=2f(1-\zeta)\left(\frac{r+1}{\varrho}-1\right).
\end{equation}
Between the bodies $k_Z=4f$ cancels $k_{\rm BW}=-4f$, removing the strut.

Only $A^{\varphi\varphi}=e^{2\mathcal K}/\rho_W$ depends on $\mathcal K$. Its fractional change is $2b\,k_W$ to this order. Returning to Cartesian components and using $\bar A^{ij}(e_\varphi)_j=(e_\varphi)^i$, we obtain
\begin{equation}
 h_W^{ij}=2k_W\,(e_\varphi)^i(e_\varphi)^j .
\end{equation}

It remains to impose the $Z_i$ equation, which at $\lambda=0$ is the harmonic constraint. For general $\lambda$ we require $\partial_jh_\lambda^{ij}=-4\lambda f\bar A^{iz}g$. A linearised diffeomorphism of the background keeps the other linearised equations satisfied, gives $h_\lambda=h_W+\mathcal L_\xi\bar A$ and shifts the scalar response to $-1/\varrho+\xi^i\partial_i\bar\phi$. Since $\partial_j(\mathcal L_\xi\bar A)^{ij}=D_0\xi^i$, we need
\begin{equation}
 D_0\xi^i=-\partial_jh_W^{ij}-4\lambda f\bar A^{iz}g .
\end{equation}
The azimuthal perturbation has $h_W^{zj}=0$, so $D_0\xi^z=-4\lambda fD_0v$. Fixing the displacement to vanish at the heavy source (the source-preserving prescription) gives $\xi^z=-4\lambda f(v-v_1)$. By linearity, $\xi=\xi_0+\lambda\xi_g$ with $\xi_0^z=0$, and hence
\begin{equation}
 h_\lambda=h_0+\lambda h_g,\qquad
 h_0=h_W+\mathcal L_{\xi_0}\bar A,\qquad h_g=\mathcal L_{\xi_g}\bar A .
\end{equation}
Thus $h_g$ is pure gauge, unlike $h_0$, with the generator $\xi_g$ anticipated above~\eqref{eq:K}.

\paragraph{The cubic action as a boundary term.}
At $\lambda=0$ only $\mathcal S_{\rm EH}$ has a cubic vertex, so $C_3(a;0)=\frac1{16\pi}\int_\DR\dd^3x\,\mathcal L_3$, with $\mathcal L_3$ its cubic density on the first response. At $d=3$ this density is a divergence away from the sources. In the Weyl representative the scalar vertex vanishes, since $h_W$ is azimuthal and the scalars are axisymmetric, and the curvature density $\sqrt\gamma\,R[\gamma]=-2\rho_W(\partial_{\rho_W}^2+\partial_z^2)\mathcal K$ is a divergence at each order, since $\rho_W$ is harmonic in the meridional plane.

Restoring the constraint adds another divergence. Interpolate along $h_t=h_W+t\,\mathcal L_{\xi_0}\bar A$, with scalar response $-1/\varrho+t\,\xi_0^i\partial_i\bar\phi$. By diffeomorphism invariance, the change in the cubic vertex is, up to a divergence, minus the variation of the quadratic vertex under the Lie derivative of the response, and the linearised equations leave only the multiplier term. Since $\xi_0^z=0$ preserves $\partial_ih_t^{iz}=0$, it also gives $\partial_i(\mathcal L_{\xi_0}h_t)^{iz}=0$, and as $Z^{(1)}$ is longitudinal,
\[
 \partial_i Z^{(1)}_j(\mathcal L_{\xi_0}h_t)^{ij}
 =\partial_i\bigl[Z^{(1)}_z(\mathcal L_{\xi_0}h_t)^{iz}\bigr].
\]
With no strut and no flux at infinity, only the fluxes into small spheres around the two sources remain, together with their dimensional corrections.

\paragraph{The light source.}
The light source supplies all of~\eqref{eq:F3ref}. Near it, with $\mathbf X=\mathbf x-\mathbf e_z$, the frozen scalar operator becomes $-\Delta_{\mathbf Y}$ for $\bar A_*=\mathrm{diag}(1,1,1-a^2)$ and $\mathbf X=\bar A_*^{1/2}\mathbf Y$; write $\mu=Y_z/|\mathbf Y|$. The singular scalar response is $\psi=-1/\varrho_*$ with $\varrho_*=\sqrt{1-a^2}\,|\mathbf Y|$. The relevant displacement is $\boldsymbol\xi_{0\perp}=-a\mathbf X_\perp\varrho_*/(1-a^2)^2$, since $-\Delta_{\mathbf Y}$ maps it to $4a\mathbf X_\perp/[(1-a^2)\varrho_*]$, the leading term of $-\partial_jh_W^{ij}$. Regular linear terms give power divergences, and regular quadratic terms integrate to zero by parity. Only the scalar kinetic term contributes to the finite flux, through the current $-2\boldsymbol\xi_0(\nabla\psi\cdot\bar A_*\nabla\psi)+4(\boldsymbol\xi_0\cdot\nabla\psi)\bar A_*\nabla\psi$. Its inward flux through the spheres $|\mathbf Y|={\rm const}$ is
\[
 C_{3,L}=\frac{a}{4(1-a^2)^2}\int_{-1}^1(1-\mu^2)\,\dd\mu
        =\frac{a}{3(1-a^2)^2}.
\]
These spheres receive no dimensional correction: the critical \emph{density} has angular factor $(p+2)\mu^2-1$, whose mean vanishes for every $p$ since $\langle\mu^2\rangle=1/(p+2)$, whereas the flux has angular weight $1-\mu^2$.

Table~\ref{tab:ledger} uses round spheres $|\mathbf X|=\eta$ instead, on which $|\mathbf Y|=\eta/\sqrt{1-a^2\mu^2}$. The tilt changes the strict flux to
\begin{equation}\label{eq:lightsph}
 C^{\rm sph}_{3,L}=\frac a{4(1-a^2)^2}\int_{-1}^1
 (1-\mu^2)\left(1-\frac{a^2\mu^2}{1-a^2\mu^2}\right)\dd\mu ,
\end{equation}
and the upper limit of the $|\mathbf Y|^{-1-2\epsilon}$ integral now gives a factor $(1-a^2\mu^2)^\epsilon$. Its logarithm yields, after integration by parts with the primitive $\mu(1-\mu^2)$,
\begin{equation}\label{eq:lightDR}
 C^{\DR}_{3,L}=\frac a{8(1-a^2)^2}\int_{-1}^1
 (1-3\mu^2)\log(1-a^2\mu^2)\,\dd\mu
 =\frac a{4(1-a^2)^2}\int_{-1}^1
 (1-\mu^2)\frac{a^2\mu^2}{1-a^2\mu^2}\,\dd\mu .
\end{equation}
The two factors multiplying $1-\mu^2$ add to unity, so the total does not depend on the shape of the cutoff.

\begin{table}[t]
\centering\small
\begin{tabular}{cccccc}
\toprule
order & heavy, strict & heavy, dimensional & light, strict & light, dimensional & total\\
\midrule
$a$ & $0$ & $0$ & $1/3$ & $0$ & $1/3$\\
$a^3$ & $0$ & $0$ & $3/5$ & $1/15$ & $2/3$\\
$a^5$ & $227/35$ & $-227/35$ & $88/105$ & $17/105$ & $1$\\
$a^7$ & $23556556/1157625$ & $-23556556/1157625$ & $334/315$ & $86/315$ & $4/3$\\
$a^9$ & $\mathsf h_9(r_{\rm m})$ & $-\mathsf h_9(r_{\rm m})$ & $4409/3465$ & $1366/3465$ & $5/3$\\
$a^{11}$ & $\mathsf h_{11}(r_{\rm m})$ & $-\mathsf h_{11}(r_{\rm m})$ & $66557/45045$ & $23533/45045$ & $2$\\
\bottomrule
\end{tabular}
\caption{Contributions of the two sources to $C_3(a;0)$ in direct calculations with the generic-dimensional fields: strict three-dimensional fluxes through small harmonic spheres, and their dimensional corrections. The light columns are the expansions of~\eqref{eq:lightsph} and~\eqref{eq:lightDR}. The entries use the Cartesian connection form of the cubic density; in the Einstein--Hilbert form a divergence shifts the strict heavy flux at $a^5$ to $867/35=227/35+128/7$. From $a^7$ on, the strict heavy term depends on the radius $r_{\rm m}$ at which inner and outer expansions of the response are matched, and the dimensional term cancels it for every $r_{\rm m}$; the $a^7$ entries are at $r_{\rm m}=1$. The row $a^{11}$ is from the direct calculation of Section~\ref{sec:checks}.}
\label{tab:ledger}
\end{table}

\paragraph{The heavy source.}
Dimensional continuation cancels the heavy flux order by order. For example, the heavy entries at $a^5$ in Table~\ref{tab:ledger} come from two families with $\alpha=-2,-4$, and by~\eqref{eq:critical}
\[
 [a^5]C_{3,H}=
 \underbrace{\frac{227}{35}}_{\rm strict}
 +\underbrace{\frac{1}{-2}\,\frac{1376}{105}
 +\frac{1}{-4}\Bigl(-\frac{4}{15}\Bigr)}_{\rm dimensional}=0 .
\]
Here the critical coefficients are only $O(\epsilon)$, because this cubic density contains continued divergences. A divergence at generic $d$ gives opposite fluxes on the two sides of the excision sphere, so its strict flux is cancelled by its continuation. We show that, modulo such divergences, every critical coefficient is $O(\epsilon^2)$, so that the radial pole leaves no finite term.

First, near the heavy source we separate the tide from the force. The bulk density of the constrained action changes only by a divergence, and the heavy source term not at all since $z=0$ there, under shifting the scalar response and the multiplier together, $\psi\mapsto\psi+c z$ and $Z_z^{(1)}\mapsto Z_z^{(1)}+2c\,\frac{p+1}{p}\,\bar\phi$. The shifts cancel in the metric equation, $z$ is harmonic, and since $\partial_i h_0^{iz}=0$ the cubic vertex changes by a divergence. At $p=1$, $\bar\phi=-aG_H$, so $c=1/(1-a^2)$ leaves two fields that are regular at the heavy source in the Weyl chart: the tide $\psi=-G_L+cz$ and the force term $Z_z^{(1)}=-4fG_L$.

Second, each radial family of the response is analytic in $\epsilon$ and has a regular Weyl representative at $p=1$, once the coordinate changes that remove poles are made and their currents kept. We outline the classification of the local modes behind this statement; its consequences are tested by the direct calculations of Table~\ref{tab:ledger}. To track the axial coordinate, write $A^{iz}\partial_i Z=A^{ij}\partial_i Z\,\partial_j X_{\rm c}$ for $Z=Z_z$ and $X_{\rm c}=z$ in the harmonic chart. In another chart $X_{\rm c}$ is a harmonic scalar, whose perturbation we call the coordinate mode. For $r^s(a/r^p)^m$ in a harmonic of degree $\ell$ the radial denominator is $(s-mp-\ell)(s-mp+\ell+p)$, so a decaying resonance at $p=1$ requires $m_*=s+\ell+1$. For free regular modes $s=\ell$, and for coordinate modes driven by a multiplier of degree $j$, $s=j+2$ and $\ell=j,j\pm2$. In both cases $m_*$ is odd while only even $m$ occur, and for coordinate modes the possible growing resonances at $m=2,4$ have vanishing numerators at $p=1$. When the multiplier drives the scalar, or the scalar drives the coordinate, a driving mode of degree $j$ gives $s=j+1$, $\ell=j\pm1$ and odd $m$. If the scalar has degree at least two, a combination of the driving mode and its radial derivative solves the forced equation through $O(\epsilon)$, and at $p=1$ it is a polynomial that stops before $m_*$. Below $m_*$ the recurrence fixes the coefficients uniquely. At $m_*$ the trial coefficient is $O(\epsilon)$ and multiplies a simple zero; since the residual is $O(\epsilon^2)$, so is the exact numerator, and no finite decaying mode survives. The fixed charge excludes a free monopole. The exceptional forced dipole has denominator $4-(m-1)p$ and a single zero of the numerator at $m=5$. Its finite tail scales as $a^5r^{3-5p}$, which coincides with a translation $r^{-1-p}$ only at $p=1$. The coordinate change that removes it starts at $a^4r^{4-4p}$, which vanishes at the source by continuation from $p<1$, so the centre stays fixed.

Third, we construct a completion whose cubic density vanishes doubly. In Weyl coordinates the meridional density is independent of the metric exponent. Give the regular perturbations amplitude $t$. The first derivatives of the exponent are quadratic in the fields, as in~\eqref{eq:BW}, so its change stops at $U=tk+t^2\mathsf K_2$, including the terms from $Z$ and $X_{\rm c}$. Continue the polynomials $k$ and $\mathsf K_2$ in $r$, $a$ and $\zeta$ monomial by monomial, with $S=1-\zeta^2$, $\sigma_p=r^2(1-a^2/r^{2p})$ and
\[
 \gamma=e^{2U}\bigl(\dd r^2+\sigma_p\,\dd\zeta^2/S\bigr)
        +\sigma_p S\,\dd\Omega_p^2 .
\]
The scalar terms are at most quadratic in $t$, and the curvature density of the two-dimensional base is linear in $U$. Only the curvature of the symmetry sphere contributes at cubic order,
\begin{equation}\label{eq:densityid}
 [t^3]\mathcal L_{\rm comp}
 =p(p-1)\,r^{p-1}
 \left(1-\frac{a^2}{r^{2p}}\right)^{\epsilon/2}
 S^{(p-3)/2}\left(4k\mathsf K_2+\frac43 k^3\right),
\end{equation}
up to an analytic normalisation. The first zero is the explicit factor $p-1$. For the second, the polynomial in parentheses has no negative powers of $r$ at $p=1$, so reaching $r^{-1}$ requires a nonconstant term of the binomial expansion, and every such term carries another factor of $\epsilon$. Axis regularity gives $k,\mathsf K_2=O(S)$, so there is no angular pole.

Finally, give the actual background and first response the same higher powers of $t$. The background and linearised equations ensure that the cubic density changes only by a divergence. The two paths differ by $\delta X=O(\epsilon)$ in each family, and since the completed path solves the field equations at $p=1$, its residual $\mathcal E_{\rm comp}$ is also $O(\epsilon)$. Modulo divergences,
\[
 \mathcal L_{\rm actual}-\mathcal L_{\rm comp}
 =\mathcal E_{\rm comp}\cdot\delta X+O(\delta X^2)=O(\epsilon^2).
\]
Only the light flux remains, which proves~\eqref{eq:F3ref}. The direct calculations of Table~\ref{tab:ledger} confirm the cancellation through $a^{11}$.

\section{Dimensional regularisation and endpoint terms}\label{sec:dimreg}

Unlike the constrained action, the pairings have only a simple zero at the heavy source, which leaves a finite endpoint term. In the chart below this endpoint gives all of $\mathcal J_0$, while for $K$ a strict volume integral remains.

\paragraph{The first endpoint in $K$.}
At order $a^2$ on harmonic spheres, only $-2G_LG_H\bar A^{iz}\partial_i v_L$ contributes to the critical mean. It picks out the constant in $G_L$ and the linear term in $v_L$, respectively $1$ and $z/2$ at $p=1$. Both remain harmonic at generic $p$, so we need $\langle-\bar A^{zz}G_H\rangle$ up to an analytic factor equal to one at $p=1$. Write the radial eigenvalue of $\bar A$ as $A_r=1+\beta a^2r^{-2p}+\cdots$, with $\beta(1)=-1$. Then $\partial_i\bar A^{ij}=0$ and $r^{p+1}A_r\partial_r G_H=\mathrm{const}$ give
\[
 \langle\bar A^{zz}\rangle=A_r+\frac{r\partial_r A_r}{p+2},
 \qquad
 G_H\propto r^{-p}\left(1-\frac{\beta}{3}a^2r^{-2p}+\cdots\right).
\]
After multiplication by $r^{p+1}$, the coefficient of $r^{-1-2\epsilon}$ is $-\beta[(2-p)/(p+2)-1/3]=-\frac49\epsilon+O(\epsilon^2)$. With the factor $\Omega_2/\pi=4$,~\eqref{eq:critical} gives
\[
 [a^2]\,\frac K\pi
 =\underbrace{-\frac{14}9}_{\rm strict}
  +\underbrace{4\cdot\frac{-4/9}{-2}}_{\rm endpoint}
 =-\frac{14}9+\frac89=-\frac23 .
\]
Section~\ref{sec:pairings} gives the strict term. At $a^6$ it even has the wrong sign on its own.

\paragraph{A chart adapted to the constraint.}
Keep $z$ fixed and replace the distance $s_\perp$ from the axis in the harmonic chart by $\rho$, defined by
\[
 \rho^p\,\dd\rho=s_\perp^p(A^{zz}\dd s_\perp-A^{s_\perp z}\dd z),
 \qquad \rho|_{s_\perp=0}=0 .
\]
The constraint $\partial_i A^{iz}=0$ makes the right-hand side closed. In $(\rho,z)$ the meridional density, including the Jacobian, becomes $\rho^p\,\mathrm{diag}(B,1)$. At $p=1$ these are Weyl coordinates and $B=1$. Both sources stay in place: the monopole that the anisotropic operator induces at the heavy source is required to keep its charge flux fixed.

\paragraph{Localisation of $\mathcal J_0$.}
Write $h_0=H+\mathcal L_\xi\bar A$, with $H$ the response in the adapted chart pulled back to the harmonic chart. Since $\xi^z=0$ and $D_0\xi^i=-\partial_jH^{ij}$, the gauge identity~\eqref{eq:pairings} combines with the Hessian in~\eqref{eq:Jdef} to give, away from the sources,
\[
 h_0^{ij}T_{ij}
 =\partial_i\bigl(\mathcal F^i+2gH^{ij}\partial_jv\bigr)
  +H^{zz}g^2-2H^{ij}\partial_i g\,\partial_jv .
\]
The divergence integrates to zero at generic $d$, and $\xi$ vanishes at both sources, so unlike the gauge transformation of Section~\ref{sec:ward} it leaves no contact term. In the adapted chart only $H^{\rho\rho}=\rho^p\bar B h_B$ contributes, where $h_B=[b]\log B$. With $\Omega_p$ the area of the unit $p$-sphere,
\[
 \mathcal J_0=-\frac1\pi\FP_{p\to1}\Omega_p\!\int_\DR
 \rho^p\bar B h_B\,\partial_\rho g\,\partial_\rho v\,\dd\rho\,\dd z,
 \qquad
 K=\FP_{p\to1}\Omega_p\!\int_\DR
 \rho^p g^2\,\partial_zv\,\dd\rho\,\dd z .
\]
At $p=1$, $h_W$ is purely azimuthal, so $h_B=0$. Near the light source the integrand is integrable, going as $\varrho^{2-2p}$ and $\varrho^{1-p}$ at worst, and the open axis and infinity are regular. Thus only the heavy endpoint contributes to $\mathcal J_0$. On harmonic spheres the same value splits differently. The direct calculation of Section~\ref{sec:checks} gives
\[
 [a^3]\mathcal J_0=\underbrace{-\frac{472}{45}}_{\rm strict}
 +\underbrace{\frac{472}{45}+\frac49}_{{\rm endpoint}\,=\,164/15}=\frac49 .
\]
The continuation of the divergence cancels its strict flux, and the remaining $4/9$ comes from the radial term.

\paragraph{Absence of poles.}
Although $r^{-2\epsilon}-r^{-4\epsilon}$ tends to zero, its integral against $\dd r/r$ on $(0,1)$ is $-1/(4\epsilon)$, so each family must be tested separately. In the adapted chart at $p=1$ the regular factors are Cartesian polynomials order by order, and the heavy factors are rod averages,
\begin{equation}\label{eq:rods}
 G_H=\frac1{2a}\int_{-a}^a\frac{\dd t}{\sqrt{\rho^2+(z-t)^2}},\qquad
 v_H=\frac1{4a}\int_{-a}^a\sqrt{\rho^2+(z-t)^2}\,\dd t-\frac{a^2}6\,G_H ,
\end{equation}
where $v_H=v+\varrho/2$. Put $s_c^2=\rho^2+z^2$. For example, $[a^{2n}]G_H=P_{2n}(z/s_c)/[(2n+1)s_c^{2n+1}]$. With this single heavy factor in $K$, a critical term must scale as $s_c^{-3}$ before the measure. The regular factor must therefore have degree $2n-2$, two below the heavy harmonic, so the angular mean vanishes. The same gap occurs for $\nabla G_H$ in $\mathcal J_0$ and for $\nabla v_H$ in both pairings, where the regular degree and the lowest heavy degree are $(2n-1,2n+1)$ and $(2n-3,2n-1)$, respectively. At $p=1$ the two-heavy critical terms vanish by parity, or because $h_B$ vanishes, and the purely heavy term in $K$ is odd.

Thus every critical angular mean vanishes at $p=1$. Since the individual families are analytic there, only their first dimensional derivatives enter the endpoint rule, each with its own weight $1/\alpha$. This also justifies setting $d=3$ in the analytic prefactors of~\eqref{eq:F3assembly}.

\section{From the pairings to the closed form}\label{sec:pairings}

Both pairings reduce to elementary functions, dilogarithms and sums over products of adjacent modes of $G_L$. In prolate coordinates $\rho^2=a^2(x^2-1)(1-y^2)$, $z=axy$, related at $d=3$ to the harmonic coordinates by $ax=r$ and $y=\zeta$,
\[
 G_L=\frac1a\sum_{j\ge0}(2j+1)\hat Q_j P_j(x)P_j(y),
 \qquad \hat Q_j=Q_j(1/a),\qquad 1<x<1/a ,
\]
where $Q_j$ is the Legendre function of the second kind, $Q_0(x)=\atanh(1/x)$. The rod is at $x=1$ and the light source at $x=1/a$, hence the factor $\hat Q_j$ for each light mode.

\paragraph{The constrained pairing.}
Separating the tide and the force as in Section~\ref{sec:reference}, we obtain
\begin{equation}\label{eq:J0result}
\begin{gathered}
 \mathcal J_0(a)=
 \underbrace{\frac{2a}{3(1-a^2)}-\frac23\atanh a}_{\rm tide}
 \underbrace{-\frac{4a^2}{1-a^2}\sum_{j\geq1}\varpi_j\,\hat Q_j\hat Q_{j+1}}_{\rm force},
 \\
 \varpi_j=\frac{2j(j+1)(3j^2+5j-4)}{(j+2)(2j-1)(2j+1)(2j+3)(2j+5)} .
\end{gathered}
\end{equation}

For the tide, the shifted potential on the axis, $\psi(z)=-1/(1-z)+z/(1-a^2)$, has the same value at both rod ends. Subtracting this constant and expanding on the rod, $z=ay$,
\[
 \frac{\psi(z)-\psi(a)}{z^2-a^2}
 =-\frac1{(1-a^2)(1-ay)}
 =\sum_{\ell\ge2}c_\ell P_\ell''(y).
\]
Two light kernels give no endpoint, by angular degree, and one heavy kernel none, by parity; with two heavy kernels only even $\ell$ contribute. Per unit $a^3c_\ell$ the first dimensional correction to $h_B$ gives $2(\ell+2)/3$ in the normalised critical coefficient. Dividing by $\alpha=-(\ell+2)$ and multiplying by $\Omega_2/2\pi=2$ gives $-4/3$ for every even $\ell$. Since $\int_{-1}^1(1-y^2)P_\ell''(y)\,\dd y=2[1+(-1)^\ell]$,
\[
 \mathcal J_{\rm tide}
 =-\frac{4a^3}{3}\sum_{\ell=2,4,\ldots}c_\ell
 =\frac{a^3}{3(1-a^2)}\int_{-1}^1\frac{1-y^2}{1-ay}\,\dd y
 =\frac{2a}{3(1-a^2)}-\frac23\atanh a .
\]

For the force, the constant part of $-4fG_L$ drops out, since only its derivatives enter the metric equation. A mode of degree $j\ge1$ pairs with a light mode of degree $q$ and one heavy kernel. The coordinate response enters in two radial families, with $\alpha=-(j+q+1)$ and $-(j+q+3)$, whose strict values cancel but whose endpoint weights differ. For the coordinate mode $U$ of degree $j$, take $\xi^z=-U$ and $h_\xi=\mathcal L_\xi\bar A$ with $h_\xi^{zz}=h_\xi^{\rho z}=0$. With $w=\xi^i\partial_i g$, varying the harmonic equation for $g$ gives $\partial_i(h_\xi^{ij}\partial_jg+\bar A^{ij}\partial_jw)=0$ away from the sources. Multiplying by $v$ and using its equation and $\partial_i(\rho^p\xi^i)=-2\rho^p\partial_zU$ gives
\[
 h_\xi^{\rho\rho}\partial_\rho g\,\partial_\rho v
 =\partial_i\!\left[
 v h_\xi^{ij}\partial_jg+\bar A^{ij}(v\partial_jw-w\partial_jv)
 -\tfrac12\rho^p\xi^i g^2\right]-\rho^p g^2\partial_zU .
\]
The radial derivative of the flux supplies the factor $\alpha\epsilon$, so the current needs only the strict adjoint. The last term couples only adjacent degrees, by Gegenbauer orthogonality at generic $d$. For $|j-q|\ne1$ the current flux cancels the remaining metric contribution; this requires retaining the flux at $x=1$ fixed by the rod densities~\eqref{eq:rods}, including $-a^2G_H/6$ in $v_H$. For $q=j\pm1$ the two projections needed after integration by parts are
\[
 I_n=\int_0^1(1-x^2)P_n'(x)^2\,\dd x=\frac{n(n+1)}{2n+1},
 \qquad L_n=-\int_0^1P_n(x)P_{n+2}(x)\log(1-x^2)\,\dd x=\frac1{2n+3},
\]
both of which follow from the Legendre equation. With $N_j=(2j-1)(2j+1)(2j+3)$, and labelling the multiplier degree first, the two contributions to $\varpi_j$ are
\[
 \begin{aligned}
 \varpi_{j\to j+1}
 &=\frac{2j(j+1)}{(j+2)N_j}
 \left[-2+\frac{2j-1}{2(2j+3)}I_{j+2}+(j+2)(j+3)L_j\right],\\
 \varpi_{j+1\to j}
 &=\frac{2(j+1)}{N_{j+1}}
 \left[\frac{10j+1}{2(2j+1)}I_{j-1}-j(j-1)L_{j-1}\right].
 \end{aligned}
\]
Their sum gives~\eqref{eq:J0result}. For example, the second term vanishes at $j=1$, leaving $\varpi_1=\tfrac4{45}(-2+\tfrac6{35}+\tfrac{12}5)=\tfrac{16}{315}$. With $\hat Q_1\simeq a^2/3$ and $\hat Q_2\simeq2a^3/15$, the force first contributes $-128a^7/14175$. The tide alone thus gives $\mathcal J_0$ through $a^5$, and with $\frac47a^7$ from the tide the force gives the coefficient of $a^7$ in~\eqref{eq:Kseries}. The direct calculation of Section~\ref{sec:checks}, through $a^9$, therefore tests the tidal coefficients as well as $\varpi_1$ and $\varpi_2$.

\paragraph{The scalar functional.}
The volume and the endpoint must use the same cutoff. We compute the volume $B_{\rm vol}$ on the spheres $s_c={\rm const}$ and the endpoint $E_{\rm sep}$ on harmonic spheres $r=ax={\rm const}$, then convert the volume to the latter cutoff,
\begin{equation}\label{eq:Ksplit}
 \frac K\pi=B_{\rm sep}+E_{\rm sep}
 =B_{\rm vol}-4\mathcal R+E_{\rm sep},\qquad
 4\mathcal R=B_{\rm vol}-B_{\rm sep}.
\end{equation}

For the strict volume, expand $(G_L-G_H)^2\partial_z(v_L+v_H)$ by the number of heavy factors. The purely heavy term is odd, and the purely light term $\tfrac12\partial_zG_L$ contributes a flux at infinity. At positive orders the one- and two-heavy terms give, respectively,
\[
 [a^{2n}]B_{\rm vol}=
 \frac{\sqrt\pi\,\Gamma(2n)}{\Gamma(2n+\tfrac12)}
 \frac{4n^2-2n+1}{3(4n^2-1)}-\frac2{3(2n-1)},\qquad n\ge1 .
\]
The first follows by integrating the multipoles of~\eqref{eq:rods} against $G_L^2$. For the second, average the three-centre integral over two points on the rod and keep the even part in $a$. Summing with $B_{\rm vol}(0)=4/3$ gives~\eqref{eq:Bresult}. As for the light flux, only the logarithm of the ratio of the two radii enters: $s_c^\delta-r^\delta=r^\delta[\delta\log(s_c/r)+O(\delta^2)]$, so only the radial pole of the strict integral survives as $\delta\to0$. Here $\log(s_c/r)=\tfrac12\log[1-(1-y^2)/x^2]$, and continuing the radial variable $x$ gives the integral~\eqref{eq:Rres}, with $\mathcal R=a^2/3+32a^4/315+O(a^6)$.

For the endpoint, the heavy adjoint has degrees $0$ and $2$, and the light adjoint sourced by degree $j$ has degrees $j-2$, $j$ and $j+2$. The axial derivative, including the Jacobian, acts at $p=1$ as $(x^2-1)y\partial_x+x(1-y^2)\partial_y$ in units of the focal length, and changes the degree by one. These selection rules hold for Gegenbauer modes at generic $p$, so they survive differentiation in $p$. Thus only $|j-q|=1,3$ contribute, with weights $-4/(j+q+3)$ for the particular solution and $-4/(j+q+1)$ for the homogeneous part of the adjoint, which couples only adjacent degrees and is fixed by matching at $x=1/a$. Two applications of the Legendre recurrence give
\[
 (j+2)(j+3)\hat Q_j\hat Q_{j+3}
 =\left[\frac{(2j+3)(2j+5)}{a^2}-(j+2)^2\right]\hat Q_j\hat Q_{j+1}
 -\frac{(j+1)(2j+5)}a\hat Q_j^2 ,
\]
and the same recurrence reduces the squares to adjacent products, with $\hat Q_0^2=a\hat Q_0(\hat Q_1+1)$ at the lower end. The squared central binomial coefficients, from $P_{2n}(0)=(-1)^n\binom{2n}n/4^n$, are summed with the addition theorem used in Appendix~\ref{app:moments}, averaging its angular kernel over $\varphi\in[0,\pi]$ at relative cosine $\cos\varphi$:
\[
 \sum_{j\ge0}(2j+1)P_j(0)^2\hat Q_j^2
 =\int_0^1\frac{\dd s}{\sqrt{\Delta[\Delta+4s(1-s)]}}
 =\frac{\arcsin a}{\sqrt{\Delta}},\qquad \Delta=a^{-2}-1 .
\]
This is the origin of the inverse sine in
\begin{equation}\label{eq:Erational}
\begin{gathered}
 E_{\rm sep}=E_{\rm el}+\sum_{j\geq0}
 \left(a\,\mathfrak a_j+\frac{\mathfrak b_j}a\right)\hat Q_j\hat Q_{j+1},
 \\
 E_{\rm el}=2+\frac{32}{27}\,a\atanh a
 -\frac{2(3-2a^2)}{3a\sqrt{1-a^2}}\arcsin a .
\end{gathered}
\end{equation}
The ancillary files give the rational weights $\mathfrak a_j$ and $\mathfrak b_j$ for each parity, and their bounds. With $\mathfrak b_0=-8/9$ and $\hat Q_0\hat Q_1\simeq a^3/3$ we recover the example of Section~\ref{sec:dimreg}: $[a^2](B_{\rm vol}-4\mathcal R)=-\frac29-\frac43=-\frac{14}9$ and $[a^2]E_{\rm sep}=\frac{32}{27}-\frac8{27}=\frac89$. To the orders tested directly in Section~\ref{sec:checks}, we obtain
\begin{equation}\label{eq:Kseries}
\begin{aligned}
 \frac K\pi&=\frac43-\frac23a^2-\frac4{45}a^4+\frac{38}{2835}a^6+\frac{1228}{23625}a^8+O(a^{10}),\\
 \mathcal J_0&=\frac49a^3+\frac8{15}a^5+\frac{7972}{14175}a^7+\frac{40304}{70875}a^9+O(a^{11}).
\end{aligned}
\end{equation}

\paragraph{The series form.}
Combining~\eqref{eq:J0result} and~\eqref{eq:Ksplit} in~\eqref{eq:F3assembly} and setting $a=u$ in~\eqref{eq:v2fromF3} gives
\begin{equation}\label{eq:seriesform}
\begin{gathered}
 v_{2SF}(u)=\mathcal E(u)-
 \frac{4u^5}{(1-u)^{3/2}(1+u)^{9/2}}
 \bigl[B_{\rm vol}(u)-4\mathcal R(u)+E_{\rm el}(u)-u\,\mathcal X(u)\bigr],
 \\
 \mathcal X(u)=\sum_{j\geq0}
 \left(\varpi_j-\mathfrak a_j-\frac{\mathfrak b_j}{u^2}\right)
 \hat Q_j\hat Q_{j+1},
\end{gathered}
\end{equation}
with $\varpi_0=0$ and $\mathcal E$ given in~\eqref{eq:elementary}. Neumann's integral gives $0<\hat Q_j\leq\varkappa^j\atanh u$, with $\varkappa=u/(1+\sqrt{1-u^2})<1$, and for $j\geq2$ the weights obey $|\varpi_j-\mathfrak a_j|\leq4$ and $|\mathfrak b_j|\leq2$. Truncating after $j=N\geq1$ thus gives the geometric bound
\begin{equation}\label{eq:Vtail}
 \bigl|v_{2SF}-v_{2SF}^{[N]}\bigr|
 \leq\frac{4u^6}{(1-u)^{3/2}(1+u)^{9/2}}
 \Bigl(4+\frac2{u^2}\Bigr)\atanh^2u\,
 \frac{\varkappa^{2N+3}}{1-\varkappa^2}.
\end{equation}

\paragraph{The closed form.}
Put $y=\atanh u$, $z=\coth y=1/u$ and $t=-\sinh^2y$; from here on, and in Appendix~\ref{app:moments}, $y$ and $z$ denote these variables rather than coordinates. The telescoping identity~\eqref{eq:reduction} reduces $\mathcal X$ to elementary terms and four sums of the form
\begin{equation}\label{eq:adjacentsums}
 S[w]=\sum_{j\ge0}w_jh_j,\qquad h_j=Q_j(z)Q_{j+1}(z),\qquad
 d_j=(2j+1)(2j+3).
\end{equation}
Differentiation turns each product into a difference of squares, $\partial_y h_j=(j+1)(Q_j^2-Q_{j+1}^2)$, so the addition theorem can be used again. At order $t^{n+1}$ its kernel is a polynomial of degree $n$ in the relative cosine, so each angular projection is a finite sum. The weights $1$, $(-1)^j$ and $1/d_j$ give the dilogarithmic integrals~\eqref{eq:Ifunctions}. For the fourth weight, $\chi_j=16(j+1)(2j^2+4j-1)/[3(2j-1)d_j(2j+5)]$, the last row of~\eqref{eq:moments} gives, with $B_n=n!/(\tfrac32)_n$,
\begin{equation}\label{eq:chimoments}
 \partial_y S[\chi]=-\frac{8t}{3}\sum_{n\ge0}
 \frac{(2-n)(n+1)}{(2n+3)(2n+5)}\,B_n^3\,t^n .
\end{equation}
One factor $B_n$ comes from combining the denominators and two from the angular projection, which accounts for the three half-integer parameters below. Integrating from $y=0$ gives
\begin{equation}\label{eq:chisum}
 S[\chi]=\frac89\left[y+zt\,{}_5F_4\!\left(
 \begin{matrix}1,1,1,1,3\\ \tfrac12,\tfrac32,\tfrac52,2\end{matrix};t
 \right)\right],
\end{equation}
since the coefficient of $t^n$ in the hypergeometric function is $3(2n+1)(n+2)B_n^3/[2(2n+3)]$ and $\partial_y(zt^m)=(1-2m)t^{m-1}+2mt^m$. The expansion holds first for $|t|<1$. The Legendre sums converge locally uniformly for $0<u<1$, so continuation along $t<0$ gives~\eqref{eq:Xclosed}, and hence~\eqref{eq:mainresult}, throughout this interval.

\paragraph{Other values of $\lambda$.}
Since $\partial_\lambda C_3(a;\lambda)$ is affine in $\lambda$, with value $f^2\mathcal J_0$ at $\lambda=0$, the two gauges determine the whole family,
\begin{equation}\label{eq:C3lambda}
 C_3(a;\lambda)=(1-\lambda^2)\,C_3(a;0)+\lambda^2C_3(a)+\lambda(1-\lambda)\,f^2\mathcal J_0(a),
\end{equation}
and the potential $v_{2SF}(u;\lambda)$ follows from~\eqref{eq:v2fromF3} with $C_2\to\lambda C_2$.

\section{Expansion, checks and outlook}\label{sec:checks}

The term $u^n$ in~\eqref{eq:v2full} is proportional to $G^nm^3M^{n-2}/R^n$, of post-Newtonian order $n-1$. We test the cubic action and the resummation separately.

\paragraph{The cubic action.}
Agreement with ref.~\cite{LiuYuan} through $u^{12}$ tests the correlators of Table~\ref{tab:Gammas} through $\overline\Gamma_{3,9}$. For the next correlator, a direct calculation at fixed order in $a$ reproduces all three terms of~\eqref{eq:F3assembly} separately,
\[
 [a^{11}]C_3=
 \underbrace{2}_{\rm constrained}
 +\underbrace{\frac{105272}{405}}_{\rm force}
 -\underbrace{\frac{37376}{4725}}_{\rm kernel}
 =\frac{3600742}{14175},\qquad \overline\Gamma_{3,11}=60838136832 .
\]
This calculation shares the Ward identity and the source prescription used here. It evaluates the dimensional endpoints directly, through $a^{11}$ for $C_3(a;0)$, $a^9$ for $\mathcal J_0$ and $a^8$ for $K$, without using the all-order cancellation or the resummed potential. Since $C_3$ is odd and enters~\eqref{eq:v2fromF3} with the factor $-u^2e^{3w_1}=-u^2+3u^3+O(u^4)$, this single coefficient is the only new input at both $u^{13}$ and $u^{14}$, and the agreement confirms both orders. Higher orders are predictions.

\begin{table}[t]
\centering
\small
\begin{tabular}{rll@{\hspace{2.2em}}rll}
\toprule
$n$ & $\overline\Gamma_{3,n}$ & comparison & $n$ & $\overline\Gamma_{3,n}$ & comparison\\
\midrule
1 & $2$ & $\overline\Gamma_{1,3}$, by symmetry & 9 & $1770222336/5$ & ref.~\cite{LiuYuan}\\
3 & $504$ & refs.~\cite{Foffa4PN,DamourJaranowski,Foffa5PN,Blumlein5PN,Brunello6PN,Brunello,LiuYuan} & 11 & $60838136832$ & direct calculation\\
5 & $31760$ & refs.~\cite{Foffa4PN,DamourJaranowski,Foffa5PN,Blumlein5PN,Brunello6PN,Brunello,LiuYuan} & 13 & $3370872002095104/245$ & prediction\\
7 & $2814336$ & refs.~\cite{LiuYuan,Monteiro1SF} & 15 & $305694750655086592/77$ & prediction\\
\bottomrule
\end{tabular}
\caption{Cubic correlators $\overline\Gamma_{3,n}=3!\,n!\,[a^n]C_3$ from~\eqref{eq:F3assembly}, and what they are compared with. The direct calculation at $n=11$ uses the dimensionally continued fields.}
\label{tab:Gammas}
\end{table}

\paragraph{The resummation.}
Table~\ref{tab:numbers} compares~\eqref{eq:mainresult} and~\eqref{eq:seriesform} at finite coupling. For $\mathcal X$ itself,~\eqref{eq:Xclosed} agrees with direct summation to better than $10^{-58}$ at seven values in $0.2\leq u\leq0.99$, four of them beyond $1/\sqrt2$, and the Taylor coefficients agree exactly through $u^{201}$. The ancillary files also verify~\eqref{eq:reduction} symbolically for arbitrary even and odd indices.

\begin{table}[ht]
\centering
\small
\begin{tabular}{cccc}
\toprule
$u$ & $N$ & $C_3$ & $v_{2SF}$\\
\midrule
$0.2$ & $17$ & $0.194062252678544667$ & $-0.00107388537770239410$\\
$0.5$ & $33$ & $4.53169636421277539$ & $-0.0727419675715234010$\\
$0.8$ & $67$ & $190.392985308541712$ & $-0.970166104619075893$\\
$0.95$ & $151$ & $19048.7412474616161$ & $-7.99671657194213631$\\
$0.99$ & $359$ & $1404119.04129600755$ & $-1699.96921034151307$\\
\bottomrule
\end{tabular}
\caption{The cubic coefficient $C_3$ and the potential at finite coupling, to eighteen significant digits. The series~\eqref{eq:seriesform} through $j=N$ agrees with the closed form to all digits shown, and the bound~\eqref{eq:Vtail} on its truncation error in $v_{2SF}$ is below $10^{-40}$ in each row.}
\label{tab:numbers}
\end{table}

\paragraph{Outlook.}
In summary, the Ward identity for the gauge-fixing parameter trades the cubic functional for a constrained one, whose cubic action is a boundary term carried by the light body, and two pairings with elementary scalars. At the heavy body, dimensional continuation cancels the strict flux of the constrained value, whose critical coefficients vanish to second order in $\epsilon$. In the pairings they vanish only to first order, and the continuation supplies all of $\mathcal J_0$ in the adapted chart and corrects the strict volume of $K$. We have not analysed the limit $u\to1$, where the series and the elementary terms diverge separately.

The polynomial character of regular Weyl modes, which underlies the heavy cancellation of Section~\ref{sec:reference}, also underlies the vanishing of the nonlinear static response of Schwarzschild black holes to axisymmetric tides~\cite{CombaluzierLove,KehagiasRiotto}, which include the tide of a single static companion. For general tides the response also vanishes at quadratic order~\cite{RivaLove,IteanuLove}, but tides without a common axis can induce a nonzero cubic response~\cite{Bucciotti,ParraMartinezPodoCubic,ZhangLove}. Here the same structure enters through a forced, off-shell action cubic in the light source rather than through a tidal response.

Finally, we return to the Bach--Weyl solution that motivated this work. Through cubic order in $b$, the constrained functional coincides with minus the Newtonian interaction energy of the two Weyl rods, of half-lengths $a$ and $b$ and linear density $\frac12$ at unit separation, $\frac12\int_{-b}^{b}\atanh\frac a{1+z}\,\dd z=b\atanh a+ab^3/[3(1-a^2)^2]+O(b^5)$. We have not used this observation, and we have no argument that it persists beyond cubic order. The rod energy is odd in $b$, whereas the constrained functional need only be even under reversing both charges, which allows a term of order $b^4$; whether that term vanishes is the first test of the coincidence. It belongs to third self-force order, where the quartic coefficient depends on the second-order response, so the simplification of Section~\ref{sec:setup} no longer applies; whether a Ward identity can again reduce the problem to pairings with elementary functions is the natural next question.

\section*{Acknowledgements}
I thank Riccardo Gonzo and Bohua Shen for related discussions. Large language models were used substantially in this work. The derivation was developed with ChatGPT. ChatGPT and Claude were used to write independent implementations of the formulas and to repeat parts of the calculations, and both assisted with the writing. I thank OpenAI and Anthropic for providing academic access to ChatGPT and Claude, respectively. I take full responsibility for the content of this paper. I am supported by a Royal Society University Research Fellowship.  This work is supported by the UK's Science and Technology Facilities Council (STFC) Consolidated Grant ST/X00063X/1 ``Amplitudes, Strings \& Duality''.

\appendix
\section{The result in full}\label{app:formulas}

\paragraph{The dilogarithmic part.} The function $V_{\rm dilog}$ of~\eqref{eq:mainresult} is
\begin{equation}\label{eq:Vdilog}
\begin{split}
 V_{\rm dilog}(u)={}&\mathcal E(u)+\frac{4u^4}{(1-u)^{3/2}(1+u)^{9/2}}\biggl[2\mathcal I_t-\Bigl(2+\frac{2u^2}3\Bigr)\mathcal I_c+\Bigl(\frac32-\frac{13u^2}6\Bigr)\frac{\mathcal I_s}{\sqrt{1-u^2}}\\
 &+\Bigl(\frac{11}6+\frac{23u^2}{18}\Bigr)\atanh u-\frac{10u}3+\frac{2(3-2u^2)\arcsin u}{3\sqrt{1-u^2}}-u\,B_{\rm vol}(u)+4u\,\mathcal R(u)\biggr],
\end{split}
\end{equation}
with the elementary part
\begin{equation}\label{eq:elementary}
\begin{split}
 \mathcal E(u)={}&\frac{u^3}{18(1-u)^{5/2}(1+u)^{11/2}}\Bigl[16u^4(u-2)\atanh^2u+4u(11u^4-27u^3+36u^2-9u+3)\atanh u\\
 &\qquad\qquad\qquad-(90u^4-204u^3+231u^2-81u+9)\Bigr]
\end{split}
\end{equation}
and the integrals
\begin{equation}\label{eq:Ifunctions}
 \mathcal I_s(u)=\int_0^{\atanh u}\frac{y\,\dd y}{\sinh y},\qquad \mathcal I_c(u)=\int_0^{\atanh u}y\coth y\,\dd y,\qquad \mathcal I_t(u)=\int_0^{\atanh u}y\tanh y\,\dd y .
\end{equation}
The volume $B_{\rm vol}$ and the change of cutoff $\mathcal R$ come from the scalar functional of Section~\ref{sec:pairings} and are given below.

\paragraph{Dilogarithms.} With $y=\atanh u$ and $q=e^{-y}=\sqrt{(1-u)/(1+u)}$, the integrals~\eqref{eq:Ifunctions} are
\begin{equation}\label{eq:Idilog}
\begin{aligned}
 \mathcal I_s&=\frac{\pi^2}4+y\log\frac{1-q}{1+q}-\Li_2(q)+\Li_2(-q),\\
 \mathcal I_c&=\frac{y^2}2+y\log(1-q^2)-\frac12\Li_2(q^2)+\frac{\pi^2}{12},\qquad
 \mathcal I_t=\frac{y^2}2+y\log(1+q^2)-\frac12\Li_2(-q^2)-\frac{\pi^2}{24}.
\end{aligned}
\end{equation}

\paragraph{The volume.} With $\theta=\arcsin\sqrt a$ and $\eta=\operatorname{arsinh}\sqrt a$,
\begin{equation}\label{eq:Bresult}
 B_{\rm vol}(a)=\frac56-\frac{2a}3\atanh a-\frac{\theta^2+\eta^2}{4a}+\frac{(2a^2-3a+3)\,\theta}{6\sqrt{a(1-a)}}+\frac{(2a^2+3a+3)\,\eta}{6\sqrt{a(1+a)}} ,
\end{equation}
which is even and analytic at $a=0$, with $B_{\rm vol}(0)=\frac43$.

\paragraph{The change of cutoff.} With $k=\sqrt{1-a^2}$,
\begin{equation}\label{eq:Rres}
 \mathcal R(a)=-\frac1{2ak}\int_0^\pi\Im\Bigl\{\mathfrak l(z,y)\bigl[\hat{\mathcal A}(z,y)+\hat{\mathcal P}(z,y)\,Q_0(z)\bigr]\Bigr\}\,\dd\vartheta,\qquad y=\cos\vartheta,\quad z=\frac{\cos\vartheta+\ii k\sin\vartheta}a,
\end{equation}
where
\begin{equation}
 \mathfrak l(x,y)=\frac12\log\Bigl(1-\frac{1-y^2}{x^2}\Bigr),\qquad
 \hat{\mathcal A}=\frac{a^3y\,(3x^2-3y^2+1)}6,\qquad
 \hat{\mathcal P}=a^2(x^2-y^2)(axy-1),
\end{equation}
and $Q_0(z)=\frac12[\log(z+1)-\log(z-1)]$, with principal logarithms throughout. The integrand is regular for $0<a<1$. The integral can be done by residues and gives a finite combination of logarithms and dilogarithms of algebraic functions of $a$, which is given in the ancillary files; the evaluator implements both forms.

\paragraph{The sum $\mathcal X$.} Summed as described in Section~\ref{sec:pairings}, the series $\mathcal X$ of~\eqref{eq:seriesform} is
\begin{equation}\label{eq:Xclosed}
\begin{split}
 \mathcal X(u)={}&\frac2{u^2}\,\mathcal I_t-\Bigl(\frac2{u^2}+\frac23\Bigr)\mathcal I_c+\Bigl(\frac3{2u^2}-\frac{13}6\Bigr)\frac{\mathcal I_s}{\sqrt{1-u^2}}+\Bigl(\frac{11}{6u^2}+\frac{133}{54}\Bigr)\atanh u-\frac4{3u}\\
 &-\frac{8u}{9(1-u^2)}\;{}_5F_4\!\left(\begin{matrix}1,1,1,1,3\\ \tfrac12,\tfrac32,\tfrac52,2\end{matrix};-\frac{u^2}{1-u^2}\right),
\end{split}
\end{equation}
with the integrals~\eqref{eq:Ifunctions}. With~\eqref{eq:seriesform}, it gives~\eqref{eq:mainresult} and~\eqref{eq:Vdilog}.

\section{Summing the adjacent products}\label{app:moments}

We give the reduction from the weights in the ancillary files to~\eqref{eq:Xclosed}, with $y,z,t,h_j,d_j,\chi_j$ and $S[w]$ of Section~\ref{sec:pairings}. Exponential convergence permits shifts of the summation index and differentiation on compact subintervals of $0<u<1$.

\paragraph{One telescope.} The required decomposition is
\begin{equation}\label{eq:reduction}
\begin{split}
 \mathcal X={}&\left(\frac{4z^2}3-\frac{34}{27}\right)y-\frac{4z}3+
 2z^2 S[(-1)^j]+\frac{9z^2-13}6 S[1]\\
 &-\frac{17+3z^2}6 S[1/d_j]+S[\chi].
\end{split}
\end{equation}
To check it, let $w_j$ be the weight in~\eqref{eq:seriesform} and $\tilde w_j$ the combined weight of the four sums in~\eqref{eq:reduction}. Seek $(w_j-\tilde w_j)h_j=U_j-U_{j+1}$ with $U_j$ quadratic in $Q_j,Q_{j+1}$. Cancelling the squares after substituting $(j+2)Q_{j+2}=(2j+3)zQ_{j+1}-(j+1)Q_j$ gives the form
\[
 U_j=z f_j Q_j^2+\left[\frac{j+1}{2j+1}(k_{j-1}-f_j)-z^2\frac{2j+1}{j+1}k_j\right]h_j
      +z k_jQ_{j+1}^2,\qquad f_j=\frac{(j+1)^2}{(j+2)^2}k_{j+1}.
\]
The mixed coefficient agrees for both parities upon taking $k_{-1}=0$ and
\[
 k_j=-\frac{j+1}{3(2j-1)(2j+1)^2}
 \begin{cases}
 28j^3+10j^2-j-4,& j\ \text{even},\\
 (j+1)(28j^3+62j^2+17j-5)/(j+2),& j\ \text{odd}.
 \end{cases}
\]
Since $Q_1=zy-1$, $U_0$ gives the first two terms of~\eqref{eq:reduction} and $U_j\to0$.

\paragraph{A common angular integral.} For two unit vectors at relative cosine $c$, expand each factor $(z-\mathbf n\cdot\mathbf e_i)^{-1}$ in Legendre polynomials and average their product over the unit vector $\mathbf n$. Alternatively combine the denominators with a parameter $s$ before averaging. The addition theorem then gives
\[
 \sum_{j\ge0}(2j+1)P_j(c)Q_j(z)^2
 =\int_0^1\frac{\dd s}{z^2-1+2s(1-s)(1-c)}
 =-t\sum_{n\ge0}B_nt^n\left(\frac{1-c}{2}\right)^n ,
\]
since $\int_0^1[4s(1-s)]^n\dd s=B_n$. The expansion is used near $t=0$. Rodrigues' formula gives
\[
 p_{nj}=\tfrac12\int_{-1}^1 P_j(c)\left(\frac{1-c}{2}\right)^n\dd c
 =\frac{(-1)^j(n!)^2}{(n-j)!(n+j+1)!}\quad(0\le j\le n),
\]
and $p_{nj}=0$ otherwise. Since $\partial_y h_j=(j+1)(Q_j^2-Q_{j+1}^2)$, for $y$-independent weights
\[
 \partial_y S[w]=-t\sum_{n\ge0}B_nt^n L_n[b],\qquad
 L_n[b]=\sum_{j=0}^n b_jp_{nj},\qquad b_j=(j+1)w_j-jw_{j-1}.
\]
Here the term containing $w_{-1}$ is zero. With $\nu_j=2j+1$, all four sums use the same moments:
\begin{equation}\label{eq:moments}
\begin{array}{c|c|c}
w_j& b_j& L_n[b]\\ \hline
 1 & 1 & 1/(2n+1)\\
 (-1)^j & (-1)^j\nu_j&1\\
 1/d_j & -1/(\nu_j^2-4) &1/(2n+3)\\
 \chi_j & b^\chi_j & \dfrac{8(2-n)(n+1)}{3(2n+3)(2n+5)}B_n^2
\end{array}
\end{equation}

For the first row integrate the polynomial against $\sum_{j\ge0}P_j(c)=[2(1-c)]^{-1/2}$, understood as the limit of the generating function from below. The second row evaluates the polynomial at $c=-1$. For the other rows the factorials give, for $n\ge1$ and any constant $\beta$,
\[
 [(2n+1)^2-\beta]L_n[b]-4n^2L_{n-1}[b]=L_n[(\nu_j^2-\beta)b_j],\qquad L_0[b]=b_0.
\]
With $b_j=1/\nu_j$ and $\beta=0$ the right side evaluates the polynomial at $c=1$ and vanishes. Thus $L_n[1/\nu_j]=B_n^2$ since $B_0=1$ and $B_n/B_{n-1}=2n/(2n+1)$. With $\beta=4$ the third row follows from the first, and $c_j=1/[\nu_j(\nu_j^2-4)]$ gives $L_n[c]=-(n+1)B_n^2/(2n+3)$. For the last row, $b^\chi_j=(j+1)\chi_j-j\chi_{j-1}$ obeys $(\nu_j^2-16)b^\chi_j=-32/(3\nu_j)-16c_j$, and $\beta=16$ gives the table entry. Substitution verifies each solution, and the last row proves~\eqref{eq:chimoments}.

\paragraph{The three remaining sums.} Since $\sum B_nt^n=\int_0^1[1-4ts(1-s)]^{-1}\dd s=-y/(zt)$, the alternating sum has derivative $y\tanh y$. The third row gives $zy-1$ by the ratio of successive $B_n$. For the first row $P=\partial_y S[1]$ satisfies $(\partial_y-z)P=y$, again by the same generating function. Thus $P/\sinh y=\mathcal I_s$ since $P=O(y^2)$. Integrating from zero gives
\[
 S[1]=\cosh y\,\mathcal I_s-\mathcal I_c,\qquad
 S[(-1)^j]=\mathcal I_t,\qquad S[1/d_j]=\mathcal I_c-y .
\]
Inserting these expressions and~\eqref{eq:chisum} in~\eqref{eq:reduction} gives~\eqref{eq:Xclosed}.

\begingroup\small\setlength{\itemsep}{1pt}

\endgroup

\end{document}